\documentclass[conference]{IEEEtran}
\usepackage{booktabs,amsmath,url,xcolor,graphicx}
\usepackage{cite}
\usepackage{tikz}
\usetikzlibrary{arrows.meta,positioning}
\usepackage[hidelinks]{hyperref}

\begin{document}

\title{Answer Graders in LLM Math Reasoning Repositories}
\author{\IEEEauthorblockN{Ehsan Rassekh}
\IEEEauthorblockA{IEEE Graduate Student Member\\
Email: rassekh.ehsan@gmail.com}}
\maketitle

\begin{abstract}
Research on mathematical reasoning with large language models (LLMs) depends on \emph{answer graders}: small programs that decide whether a model answer matches the reference answer. These programs are often copied from one repository to another. This paper studies 57 popular repositories; grader files are found in 25 of them. Copies are rarely edited after they are added, and 12 of the 25 repositories contain a file that calls \texttt{eval()}, a pattern linked to a published vulnerability. Graders from different families disagree on simple inputs. On 220 model responses with one numeric answer from VerifierBench, the share of accepted responses ranges from 6.8\% to 57.7\% depending on the grader, while human annotators accept 55.9\%. The results suggest that papers should report which grader they use, and that copied grading code needs maintenance.
\end{abstract}

\section{Introduction}
Math datasets such as MATH~\cite{hendrycks2021math} and GSM8K~\cite{cobbe2021gsm8k} are standard tests for LLM reasoning, and automatic answer checks also serve as rewards in reinforcement learning~\cite{deepseek2025r1,yu2025dapo}. A math benchmark score has two parts: the model that produces the answer and the program that grades it. The first part is usually described in detail. The second part is often a file copied from an earlier project. When the original file has a bug, or when someone fixes it, the copies do not change automatically.

It is already known that rule-based verifiers can reject correct answers~\cite{huang2025verifiers}. This paper asks a different question: \textbf{how does grading code move between research repositories, and what follows from this?} Three research questions are addressed.
\begin{description}
\item[RQ1] Which grader code do repositories contain, and do they maintain it?
\item[RQ2] Do graders in use give different verdicts on the same input?
\item[RQ3] How far are their verdicts from human judgment on real model responses?
\end{description}

These questions matter for two reasons. First, readers compare math scores across papers, often when the differences between methods are small. If the graders differ, part of such a difference may come from grading and not from the model. Second, a grader can also be part of training: when it gives the reward, its mistakes can teach a model what counts as a correct answer.

The main contributions are:
\begin{itemize}
\item an inventory of grading code in 25 popular research repositories, with its families, code patterns and maintenance history;
\item an AI-assisted tracing of the grading setup behind the reported math results of each repository;
\item a controlled comparison of the graders on fixed inputs and on model responses with human labels.
\end{itemize}

\section{Related work}
\subsection{Grading mathematical answers}
To grade a free-form answer, a program usually extracts the final answer, normalizes it and compares it with the reference. Work on Minerva~\cite{lewkowycz2022minerva} and on process supervision~\cite{lightman2023verify} already relied on such automatic checks. Huang et al.~\cite{huang2025verifiers} study rule-based and model-based verifiers and show that rule-based ones are very precise but can miss correct answers written in a different format. Model-based verifiers such as xVerify~\cite{chen2025xverify} and CompassVerifier~\cite{liu2025compassverifier} aim to solve this, and recent work audits verifiers on changed versions of a question~\cite{huang2026audit}. More generally, small implementation choices in evaluation code can change LLM results and make them hard to reproduce~\cite{biderman2024trenches}. These works evaluate verifiers or evaluation frameworks as tools. This paper studies the \emph{copies} of grading code inside paper repositories.

\subsection{Code copies and their risks}
Software engineering has studied copied code for many years. Large parts of the code on GitHub are duplicates of other files~\cite{lopes2017dejavu}. Copy-paste can introduce bugs~\cite{li2004cpminer}, and inconsistent changes between copies are a source of faults~\cite{juergens2009clones}. Insecure snippets from Stack Overflow have been found in many Android applications~\cite{fischer2017stackoverflow}, and code cloning is frequent in deep learning projects~\cite{jebnoun2021clones}. This study looks at one special case: code that decides the score of a research experiment.

\section{Background: what an answer grader does}
A grader receives a model response and a reference answer, and returns a verdict. Most rule-based graders work in three steps. First, they \emph{extract} a final answer from a long response, for example the content of the last \verb|\boxed{}| command. Second, they \emph{normalize} both strings: they remove units, spaces or LaTeX formatting commands. Third, they \emph{compare} the results, either as text, as numbers with a tolerance, or as symbolic expressions with a library such as SymPy.

Each step needs design decisions, and there is no single correct choice for all of them. Consider the reference answer $\frac{25}{2}$ and the model answer $12.5$. A grader that compares values accepts it, while a grader that compares text rejects it. In other cases a tolerant rule is too generous. For example, several graders compare two numbers $a$ and $b$ with a relative tolerance $\tau$, and accept them if
\begin{equation}
|a-b| \le \tau \cdot \max(|a|,|b|).
\label{eq:tol}
\end{equation}
With $\tau=10^{-4}$, the integers $1000001$ and $1000000$ are treated as equal, because their difference is $1$ and the allowed difference is about $100$. Similarly, removing all brackets can hide the difference between the intervals $[1,2)$ and $[1,2]$. A grader is therefore a part of the definition of the score, not only a technical tool.

\section{Method}
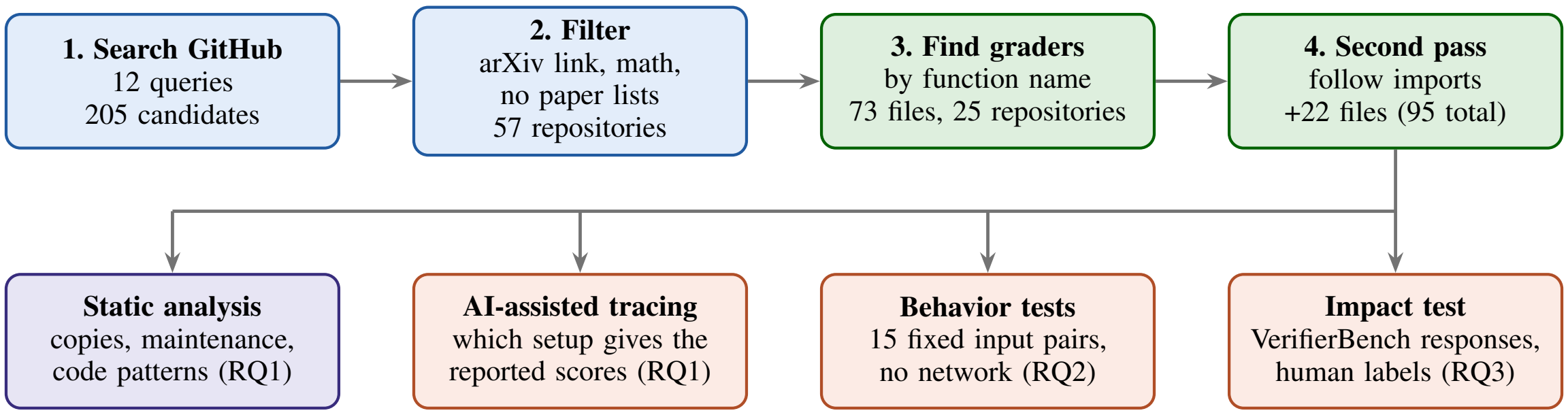
\begin{figure*}[t]
\centering
\begin{tikzpicture}[font=\footnotesize, >={Stealth[length=2mm]},
  box/.style={draw=#1!75!black, fill=#1!13, line width=0.8pt, rounded corners=4pt,
    align=center, minimum height=13mm, text width=30mm},
  link/.style={->, line width=0.9pt, draw=black!55}]
\definecolor{cblue}{HTML}{2A78D6}
\definecolor{cgreen}{HTML}{008300}
\definecolor{cviolet}{HTML}{4A3AA7}
\definecolor{corange}{HTML}{EB6834}
\node[box=cblue] (search) {\textbf{1. Search GitHub}\\12 queries\\205 candidates};
\node[box=cblue, right=7mm of search] (filter) {\textbf{2. Filter}\\arXiv link, math,\\no paper lists\\57 repositories};
\node[box=cgreen, right=7mm of filter] (find) {\textbf{3. Find graders}\\by function name\\73 files, 25 repositories};
\node[box=cgreen, right=7mm of find] (follow) {\textbf{4. Second pass}\\follow imports\\+22 files (95 total)};
\node[box=cviolet, below=12mm of search] (static) {\textbf{Static analysis}\\copies, maintenance,\\code patterns (RQ1)};
\node[box=corange, right=7mm of static] (trace) {\textbf{AI-assisted tracing}\\which setup gives the\\reported scores (RQ1)};
\node[box=corange, right=7mm of trace] (behave) {\textbf{Behavior tests}\\15 fixed input pairs,\\no network (RQ2)};
\node[box=corange, right=7mm of behave] (impact) {\textbf{Impact test}\\VerifierBench responses,\\human labels (RQ3)};
\draw[link] (search) -- (filter);
\draw[link] (filter) -- (find);
\draw[link] (find) -- (follow);
\coordinate (bus) at ([yshift=-6mm]follow.south);
\draw[line width=0.9pt, draw=black!55] (follow.south) -- (bus) -- (bus -| static.north);
\foreach \n in {static,trace,behave,impact} \draw[link] (bus -| \n.north) -- (\n.north);
\end{tikzpicture}
\caption{Study workflow. Blue: sampling. Green: finding grader files. Violet: reading code only. Orange: other analysis steps.}
\label{fig:workflow}
\end{figure*}

Fig.~\ref{fig:workflow} gives an overview of the study.

\subsection{Repository sample}
GitHub was searched with 12 queries about math reasoning, for repositories created in 2024 or later with at least 100 stars. This gave 205 candidates. Repositories were kept if their README links to an arXiv paper and mentions math, and paper lists were removed. This gave 57 repositories (snapshot: December 2026).

\subsection{Finding graders and families}
In the first pass, a file counts as a grader if it defines \texttt{math\_equal}, \texttt{is\_equiv} or \texttt{grade\_answer}. Each file is compared with three reference files, from Qwen2.5-Math~\cite{yang2024qwenmath} (\emph{qwen}), PRIME~\cite{cui2025prime} (\emph{prime\_math}), and the string-matching grader distributed with verl~\cite{sheng2024hybridflow} (\emph{verl}). Let $A$ and $B$ be the sequences of code lines of two files, without blank lines and comment lines. Their line-level similarity is
\begin{equation}
\mathrm{sim}(A,B) = \frac{2M}{|A|+|B|},
\label{eq:sim}
\end{equation}
where $M$ is the number of matching lines found by the sequence matcher of the Python \texttt{difflib} module. A file joins the family of the most similar reference if this value is at least 0.5. Similarity does not show who copied from whom. This pass found 73 files in 25 repositories~\cite{repo:pure,repo:justgrpo,repo:triattention,repo:oneshotrlvr,repo:dynasor,repo:genprm,repo:searcho1,repo:ur2,repo:miromindm1,repo:simpletir,repo:cppo,repo:deepmath,repo:ttrl,repo:stepdpo,repo:deepseekmath,repo:vineppo,repo:reasonflux,repo:oreal,repo:internlmmath,repo:gdpo,repo:entropymechanismofrl,repo:sim2reason,repo:fastrl,repo:spiral,cui2025prime}. The Qwen2.5-Math and SimpleRL-Zoo repositories are used only as family references and are not counted.

This name-based search misses graders with other function names. A second pass followed imports from the commands in README and shell files, and new candidates were checked with an AI agent. It found 22 more grading files, 95 in total. Family counts and code patterns below refer to the first 73 files unless stated otherwise.

\subsection{Behavior test}
Graders were run on 15 fixed input pairs in an isolated environment without network access. The inputs were chosen to test known patterns, so they do not measure how often such cases appear. Heavy dependencies that the grading logic does not use were replaced by stubs. Graders from the first pass were called directly on the answer pair. Some graders from the second pass expect a full solution; they received a short text with the answer in \verb|\boxed{}| and after ``Answer:''. Of the 22 new files, 15 were tested; 5 could not be run and 2 are specific to GSM8K.

\subsection{Impact test}
From the math part of VerifierBench~\cite{liu2025compassverifier}\footnote{\url{https://huggingface.co/datasets/opencompass/VerifierBench}, license CC BY-SA 4.0.} responses were taken with a human label ``correct'' or ``incorrect''. According to the dataset authors, responses on which automatic judges disagreed were passed to human annotators~\cite{liu2025compassverifier}; the number of annotators and their agreement are not reported. The labels are used as published and were not checked again, and responses labelled ``invalid'' were excluded. One final answer per response was extracted with the same rule for all graders, which left 750 responses (598 unique questions). Results are reported for all 750 and for a cleaner subset of 220 responses with one numeric answer (152 unique questions).

For response $i = 1,\dots,N$, let $g_i \in \{0,1\}$ be the verdict of a grader and $h_i \in \{0,1\}$ the human label, where $1$ means correct. Three quantities are measured, the accepted share $S$, the number of false acceptances FA and the number of false rejections FR:
\begin{align}
S &= \frac{1}{N}\sum_{i=1}^{N} g_i, \label{eq:share}\\
\mathrm{FA} &= \sum_{i=1}^{N} g_i\,(1-h_i), \label{eq:fa}\\
\mathrm{FR} &= \sum_{i=1}^{N} (1-g_i)\,h_i. \label{eq:fr}
\end{align}
A response that causes an error in a grader gets $g_i=0$. For each grader type, the range of $S$ and the median of FA and FR over its files are reported.

\section{Results}
\subsection{Copies and maintenance (RQ1)}
Table~\ref{tab:patterns} shows four code patterns. Only 6 of the 73 files were edited after they were added. However, many of the repositories are not actively developed, and other Python files in them are also rarely edited. So this number alone does not show that graders receive less care than other code. Among the 21 repositories with a known family, 11 mix two or more families.

Table~\ref{tab:families} shows how the patterns are distributed over the families. The patterns are concentrated in the \emph{qwen} and \emph{prime\_math} families, and almost all calls to \texttt{eval()} are in \emph{prime\_math}. These patterns were chosen from known reports about these two families. The zeros for \emph{verl} therefore do not mean that this grader is free of problems; as shown below, it has a different weakness.

\begin{table}[t]
\centering
\caption{Code patterns found by static analysis. A pattern in a file does not prove that the line is reached in the project's evaluation.}
\label{tab:patterns}
\small\setlength{\tabcolsep}{3pt}
\begin{tabular}{lcc}
\toprule
Pattern & Repos (of 25) & Files (of 73)\\
\midrule
Percentage handling by default & 22 & 33\\
Removes parentheses, braces & 21 & 31\\
Relative numeric tolerance & 19 & 29\\
Calls \texttt{eval()} & 12 & 17\\
\bottomrule
\end{tabular}
\end{table}

\begin{table}[t]
\centering
\caption{Grader families in the first pass (73 files). A repository can contain several families. Par.: removes parentheses; Pct.: percentage handling by default; Tol.: relative tolerance.}
\label{tab:families}
\small\setlength{\tabcolsep}{4pt}
\begin{tabular}{lcccccc}
\toprule
Family & Repos & Files & \texttt{eval()} & Par. & Pct. & Tol.\\
\midrule
\emph{qwen} & 10 & 11 & 0 & 9 & 11 & 9\\
\emph{prime\_math} & 12 & 17 & 16 & 17 & 17 & 17\\
\emph{verl} & 14 & 20 & 0 & 0 & 0 & 0\\
other & 17 & 25 & 1 & 5 & 5 & 3\\
\bottomrule
\end{tabular}
\end{table}

A family label shows similarity, not history. For example, one file labelled \emph{prime\_math} by similarity says in its header that it comes from an older line of code, so it is better seen as a shared ancestor than as a copy.

\paragraph{The \texttt{eval()} case} CVE-2026-6878~\cite{cve2026}, published on 23 April 2026, concerns the use of \texttt{eval()} in the \emph{prime\_math} grader distributed with verl. Of the 17 files with \texttt{eval()}, 16 belong to this family. All 17 were last changed before the publication date. For 13 of them, the file could be reached by following imports from a documented command. But 11 of the 12 affected repositories had no commit at all after that date. The vulnerable code therefore stays available mainly because the projects are no longer maintained, and there is no evidence that maintainers ignored a fix. The upstream verl project removed the directory that contains this grader in December 2026, which does not change existing copies.

\begin{figure}[t]
\centering
\includegraphics[width=\columnwidth]{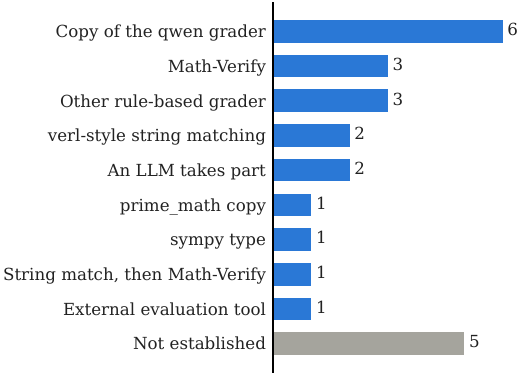}
\caption{Grading setup behind the reported math results, one per repository (25 in total). Traced by reading code and documentation; no evaluation pipeline was run.}
\label{fig:setups}
\end{figure}

\paragraph{Graders behind reported results} The documentation and the evaluation code of each of the 25 repositories were read with an AI agent to find what scores their reported math results. To check correctness, a random sample of 10 of the 25 repositories (8 with a traced setup and 2 without one) was manually verified, and all 10 matched. Fig.~\ref{fig:setups} shows the outcome. A grading setup was traced in 20 repositories (4 of them with lower confidence) and could not be established in 5. The 20 repositories use several clearly different setups. Therefore, math scores from different papers may not be directly comparable.

\begin{table*}[t]
\centering
\caption{Accepted share (range over files) and median number of false acceptances and false rejections per file.}
\label{tab:impact}
\begin{tabular}{lcccccc}
\toprule
 & \multicolumn{3}{c}{One numeric answer ($n=220$)} & \multicolumn{3}{c}{All ($n=750$)}\\
Grader type (files) & Accepted & False acc. & False rej. & Accepted & False acc. & False rej.\\
\midrule
\emph{Humans} & 55.9\% & -- & -- & 44.9\% & -- & --\\
m-verify (4) & 57.7\% & 10 & 6 & 37.9--38.1\% & 35 & 87\\
qwen (11) & 56.4--57.3\% & 11 & 10 & 29.5--36.3\% & 55 & 120\\
prime\_math (17) & 55.0--56.8\% & 11 & 13 & 29.7--31.9\% & 32 & 146\\
sympy (5) & 31.4\% & 4 & 58 & 19.2--19.3\% & 21 & 213\\
dapo (6) & 6.8\% & 2 & 110 & 6.9--9.7\% & 15 & 279\\
verl (20) & 6.8--12.7\% & 2 & 110 & 7.7--38.7\% & 7 & 286\\
\bottomrule
\end{tabular}
\end{table*}

The tracing also shows that one repository can use different graders for different purposes. In PURE, the training reward path falls back to the \emph{prime\_math} grader, while the evaluation folder uses the \emph{qwen} grader. In One-Shot-RLVR, training uses a separate reward file based on \emph{sympy}-style checks, while the reported results come from the Qwen2.5 evaluation code. Other projects combine methods, for example string matching first and Math-Verify as a second check. These observations come from reading the code; the training pipelines were not run.

\subsection{Disagreement between graders (RQ2)}
\begin{figure*}[t]
\centering
\includegraphics[width=0.93\textwidth]{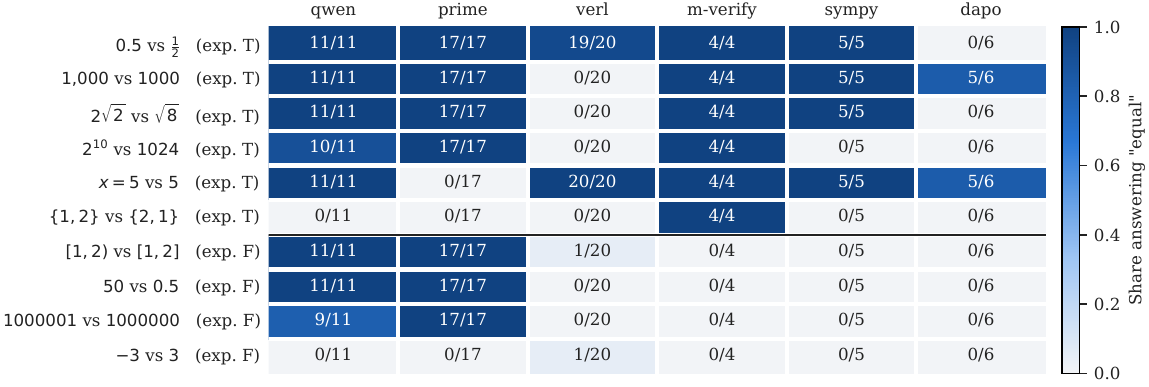}
\caption{Files that answer ``equal'' for each input pair, per grader family. ``exp.'' is the expected verdict (T: equal, F: not equal); some cases, such as $50$ vs $0.5$, can be debated. m-verify: built on Math-Verify~\cite{mathverify}. 23 files without a clear family are not shown.}
\label{fig:behavior}
\end{figure*}

In the first pass, 13 of 25 repositories contain graders that give different verdicts on at least one input. Fig.~\ref{fig:behavior} shows selected inputs.

The disagreements follow from the design of each family. The \emph{qwen} and \emph{prime\_math} files mostly accept equal values written in different forms, such as $2\sqrt{2}$ and $\sqrt{8}$. The same flexibility makes them accept pairs that are expected to be different, such as $[1,2)$ and $[1,2]$. The \emph{verl} files show the opposite behavior: they rarely accept a wrong pair, but they also reject several equal pairs that are written differently. None of the three large families accepts the sets $\{1,2\}$ and $\{2,1\}$ as equal.

The graders found in the second pass follow the same idea. The four files built on Math-Verify gave the expected verdict on all 15 inputs. This is a small test and not a proof of correctness. The six \emph{dapo}-type files compare strings and rejected most equal values in a different form.

A failure mode was also found in the code of one training reward function. If the reference answer is plain text such as \texttt{42}, the parser cannot read it and the function gives full reward to any answer. The project's own data passes a full LaTeX solution as the reference, so this probably did not affect its results.

\subsection{Distance from human judgment (RQ3)}
\begin{figure}[t]
\centering
\includegraphics[width=\columnwidth]{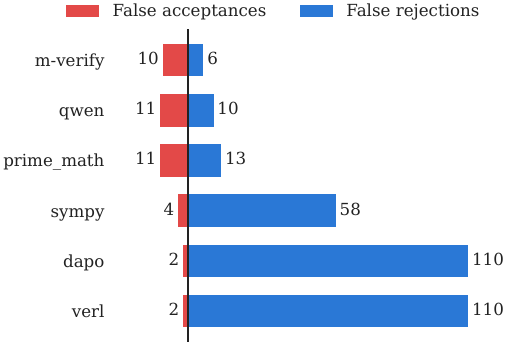}
\caption{Median number of wrong verdicts per file on the 220 numeric responses.}
\label{fig:errors}
\end{figure}

Table~\ref{tab:impact} compares graders with the human labels, and Fig.~\ref{fig:errors} shows the two kinds of error on the numeric subset.

On the numeric subset, the \emph{qwen} and \emph{verl} reference graders disagree on 109 of 220 responses, and the human label agrees with \emph{qwen} in 100 of them. A typical reason is that string matching rejects equal values such as $12.5$ and $\frac{25}{2}$. Not every difference is a bug. The \emph{sympy} type rejects fractions that are not reduced, and a comment in the code shows that this is intended. On the numeric subset, this type rejects 58 responses that human annotators accept, and the Math-Verify-based graders accept 52 of these 58.

On the full set of 750 responses, every grader type accepts a smaller share than the human annotators, and false rejections are more frequent than false acceptances. This set contains many answers that are not single numbers, such as expressions, sets or text, and these are harder to compare with rules.

The difference also appears inside single repositories. Of the 15 repositories with two or more grader files from the first pass, 12 have a gap of more than 5 points between their own files on the numeric subset, and the largest gap is about 50 points. This compares files, not confirmed pipelines. Still, it shows that choosing the wrong file in the same project could change a reported number considerably.

\section{Discussion}
The same set of responses can receive very different scores only because of the grading file in the repository. The results do not show that any published number is wrong. They show that a math score cannot be fully understood without knowing how it was graded.

\subsection{Why do the copies stay unchanged?}
Authors were not interviewed, so only possible explanations can be offered. Research code is often written for one paper and is rarely maintained afterwards. A copied file also has no version number and no link to its source, so a user does not learn about later changes. A library with releases makes such changes visible, but users must still update it.

\subsection{Recommendations}
\textbf{For authors:} report the grader, its version or commit, and the answer extraction rule together with each score. When possible, use the same grader for all compared methods, including baselines.

\textbf{For maintainers of research code:} use a maintained library with a fixed version instead of a copied file, and add a small set of test pairs that documents the expected behavior. Do not call \texttt{eval()} on model output.

\textbf{For reviewers and readers:} treat small differences between scores from different code bases with caution.

A small test set like the one used here is cheap to run. It cannot prove that a grader is correct, but it can quickly show how strict or tolerant it is.

\section{Limitations}
\begin{itemize}
\item Reported results were traced to graders by reading code and documentation, without running the pipelines and without contacting authors. The released code can differ from the code used for a paper. Therefore, no claim is made that published results are wrong.
\item Static analysis shows that code exists, not that it runs.
\item The sample covers popular repositories found by keyword search.
\item VerifierBench is designed to test verifiers, so its rates are not typical benchmark rates. During its construction, Math-Verify was one of the judges used to filter math samples~\cite{liu2025compassverifier}. This may affect the comparison for Math-Verify-based graders.
\item The study uses its own answer extraction, which can differ from each project's pipeline. Graders that raised an error on an item were counted as rejecting it.
\item Several responses answer the same question (220 responses for 152 unique questions), so the responses are not fully independent.
\item Files of the same type are near copies, so file counts are not independent evidence.
\item Some expected verdicts in the behavior test can be debated, and a different task may require a stricter rule.
\item Library versions can change the behavior of a grader. All tests used one environment (Python 3.12, SymPy 1.14.0).
\end{itemize}

\section{Conclusion}
This paper studied how answer graders spread across LLM research repositories on mathematical reasoning. Grading code was present in 25 of 57 popular repositories, often as files that are very similar to a small number of reference graders. These files were rarely edited after they were added. Some of them call \texttt{eval()}, and this code is still available in repositories that are no longer maintained.

The choice of grader has a clear effect. Graders from different families give different verdicts on simple inputs, and each family makes its own kind of mistake: tolerant rules accept some wrong answers, while string matching rejects many equal values. On 220 numeric responses, the share of accepted answers ranged from 6.8\% to 57.7\% for the same model outputs. The repositories also use clearly different setups to grade their reported math results. Scores from different papers should therefore be compared with care.

The advice is simple. Grading code should be treated as a part of the experiment: it should be reported, versioned, tested and maintained. A short description of the grader and a small set of test pairs cost little, and they make a reported score easier to understand and to reproduce.

Future work can run complete evaluation pipelines to measure how much published scores change when only the grader is replaced. It can also extend the sample to other tasks, such as code generation and science questions, and follow grader files over a longer period to see whether fixes reach their copies.

\section*{Acknowledgment}
An AI agent (Claude, Anthropic) was used as an assistant during repository inspection, mainly to help trace imports and identify the grading code used in each project. The identified grading setups were checked against the repository source code. In addition, a random sample of 10 repositories was manually verified, and all 10 cases matched the AI-assisted tracing results. The research questions, experimental design, behavior tests, and interpretation of the results were carried out by the author.

\bibliographystyle{IEEEtran}
\bibliography{refs}
\end{document}